\documentclass{article}
\usepackage{graphicx}

\usepackage{xcolor}
\usepackage{amsmath}
\usepackage{amsfonts}
\usepackage{amssymb}
\usepackage{cite}
\usepackage{graphicx}
\usepackage{fancyvrb}
\usepackage{mathtools}
\usepackage{comment}
\VerbatimFootnotes

\usepackage{a4wide}

\usepackage{caption}
\usepackage{subcaption}

\numberwithin{equation}{section}

\begin{document}

\begin{titlepage}

\begin{center}

\vspace*{1.0cm}

{\LARGE\bfseries Symmetry operators from non-BPS branes and Freed-Witten anomalies}

\vspace{1.0cm}

\large{Oren Bergman$^{a\,1}$} \normalsize{and} \large{Diego Rodriguez-Gomez$^{b,c\,2}$}

\vspace{0.7cm}

\vspace{0.25cm}

{\normalsize\itshape
$^{a}$ Department of Physics, Technion, Israel Institute of Technology,\\
Haifa, 32000, Israel
}

\vspace{0.25cm}

{\normalsize\itshape
$^{b}$ Department of Physics, Universidad de Oviedo\\
C/ Leopoldo Calvo Sotelo 18, 33007 Oviedo, Spain
}

\vspace{0.25cm}

{\normalsize\itshape
$^{c}$ Instituto Universitario de Ciencias y Tecnolog\'ias Espaciales
de Asturias (ICTEA)\\
C/ de la Independencia 13, 33004 Oviedo, Spain.
}

\vspace{0.8cm}

{\normalsize\bfseries ABSTRACT}

\vspace{0.3cm}

\begin{minipage}{0.82\textwidth}
\normalsize
In holographic theories, continuous symmetry operators are dual to non-BPS branes in the tachyon vacuum, where their surviving couplings are topological. We point out that such configurations can suffer from Freed-Witten anomalies in the presence of background fluxes, and propose that the corresponding consistency conditions must be imposed on the complete system of non-BPS branes. We illustrate this mechanism in the Klebanov-Witten theory, where the non-BPS KK monopole realizing the $U(1)_R$ symmetry requires the attachment of non-BPS D4-branes. We show that the contribution of these branes cancels against the localized Freed-Witten source term, up to removable baryonic symmetry dressing. The resulting operator agrees with the previous construction, while providing its consistent brane realization. 
\end{minipage}

\end{center}

\vfill

{\normalsize
\noindent
$^{1}$\texttt{obergman@technion.ac.il}, $^{2}$\texttt{d.rodriguez.gomez@uniovi.es}
}

\end{titlepage}

\tableofcontents

\section{Introduction and conclusions}

Continuous symmetry operators in holography are realized by non-BPS branes sitting at the boundary of $AdS$ and decayed to the tachyon vacuum, where their surviving couplings are topological, as discussed in \cite{Bergman:2024aly} (see also \textit{e.g.} \cite{Calvo:2025kjh,Calvo:2025usj,Mignosa:2026mgf,Bah:2025vfu,Bah:2026gcf,Cvetic:2025kdn,Cvetic:2023plv,Heckman:2025wqd,Waddleton:2024urs,Bah:2023tac,Heckman:2022muc,Gupta:2026lda} for related discussions). The important observation that we make in this note is that these branes are generally placed in backgrounds with nontrivial fluxes, and hence their worldvolume gauge fields may be subject to Freed-Witten anomalies \cite{Freed:1999vc}. When this happens, the brane cannot be considered in isolation; the anomaly requires additional branes ending on it, and it is the full configuration that defines the symmetry operator. Freed-Witten anomalies and their consistency conditions are, of course, well known in string theory (see \cite{Villadoro:2007tb} for a similar application, albeit in the context of BPS branes). Here we propose that the same consistency conditions must be incorporated in the construction of holographic symmetry operators from decayed non-BPS branes, a setting which, to our knowledge, has not been explicitly analyzed in this way.\footnote{A related precedent appears in \cite{Bergman:2024its}, where a magnetic tadpole, which can be interpreted as a Freed-Witten anomaly, plays a crucial role.} This is a general mechanism, potentially relevant across different symmetries and holographic backgrounds. In this note we illustrate it in the Klebanov-Witten (KW) theory, where the completion can be worked out explicitly.

The KW example is particularly transparent. In \cite{Calvo:2025usj}, a non-BPS KK monopole wrapping the base of $T^{1,1}$ was used to construct the operator implementing the $U(1)_R$ symmetry. The gauge-invariant worldvolume field strength $\mathcal{K}_3=d\omega^{(2)}+\imath_k C_4$ obeys $d\mathcal{K}_3=\imath_kF_5$ in the absence of sources. Since the KK monopole wraps $M_3\times B_4$, with $B_4=S^2\times S^2$ and $\int_{B_4}\imath_kF_5=-(2\pi)^3N$, this Bianchi identity is obstructed globally. The corresponding Freed-Witten anomaly requires $N$ additional, decayed non-BPS D4-branes 
wrapping a disk with boundary on the KK monopole.
Thus the relevant symmetry operator is described by the complete KK--D4 configuration. In particular, this supplies a necessary consistency ingredient absent from the standalone KK monopole construction of \cite{Calvo:2025usj}.

We evaluate the action of this configuration and find that it reproduces the $U(1)_R$ symmetry operator of \cite{Calvo:2025usj}, up to removable baryonic symmetry dressing. The key point is that the cross-term involving the Freed-Witten source cancels the non-baryonic contribution of the D4-branes. 
The remaining action is precisely the one evaluated in \cite{Calvo:2025usj}, now understood as the action of the complete KK--D4 configuration. Thus our analysis corrects the brane realization proposed there without changing the resulting symmetry operator. More generally, it illustrates why Freed-Witten consistency must be imposed on the complete decayed non-BPS brane system, even when the final operator is unchanged.

This agreement can also be understood directly at the level of the complete worldvolume action, extended to eight dimensions. The terms whose separate evaluation involves a choice of three-form primitive cancel between the source-free contribution and the localized Freed-Witten source, without having to make such a choice. Furthermore, while the D4-branes cancel the obstruction associated with the internal flux through $B_4$, the completed action can still depend on the eight-dimensional extension
$W_8$. For
$W_8=W_4\times B_4$, we show that this remaining dependence reproduces precisely the $U(1)_R$ 't Hooft anomaly found in \cite{Calvo:2025usj}. As discussed there, its interpretation depends on the boundary conditions. For background gauge fields it is an anomaly phase, while for dynamical fields additional topological dressing may be required, leading to non-invertible operators.

While KW is the simplest setting in which to make this point explicitly, the same considerations naturally extend to the broader $Y^{p,q}$ family of holographic backgrounds. From this perspective they are also relevant to the $\mathcal{N}=4$ SYM setting, although there the interplay with the non-Abelian structure of the brane construction makes the interpretation less immediate. More generally, the Freed-Witten completion need not be as innocuous as it is in KW. We leave for future work the exploration of these implications \cite{WIP}.

The rest of the note is organized as follows. In section \ref{nonBPSKKandFW} we review the 
seven-dimensional non-BPS KK monopole action and its Freed-Witten completion, and discuss the possible dependence on its eight-dimensional extension. In section \ref{sec:KW} we evaluate the complete operator in KW, show how the Freed-Witten contribution reduces to baryonic symmetry dressing, verify directly that the complete result is independent of the choice of three-form primitive, and show that the remaining 
extension dependence reproduces the $U(1)_R$ anomaly for $W_8 = W_4 \times B_4$.
In appendix \ref{reduction} we review the Klebanov-Witten reduction of \cite{Calvo:2025usj} and collect the formulae used in the main text. In appendix \ref{app:conifoldgeometry} we summarize the relevant aspects of the conifold geometry.

\vspace{.5cm}
\textbf{Note added}: As this work was being finalized, \cite{Chitoto:2026mem} appeared, independently making related observations on the role of Freed-Witten anomalies in the construction of symmetry operators.

\section{The non-BPS KK monopole action and its Freed-Witten anomaly}\label{nonBPSKKandFW}

We are interested in non-BPS branes after tachyon condensation, as candidates for the holographic duals of continuous symmetry operators. At the tachyon vacuum the dynamical brane tension disappears, while topological couplings survive, with an overall coefficient $\alpha$ determined by the vacuum value of a primitive of the tachyon coupling. For the moment, following \cite{Eyras:1998hn}, and assuming that only $C_4$ is turned on among the RR potentials, the relevant part of the Type IIB non-BPS KK monopole action is

\begin{equation}
S=\alpha_6 \int_{M_7} d(\imath_k\mathcal{N})+\frac{1}{2}d\omega^{(2)}\wedge d\mathcal{K}_3\,,\qquad \mathcal{K}_3=d\omega^{(2)}+\imath_k C_4\,.
\end{equation}
Here $k$ denotes the Killing vector along the KK isometry, and $\omega^{(2)}$ is a worldvolume two-form. Under the gauge transformations

\begin{align}
& \imath_k \mathcal{N}\rightarrow \imath_k \mathcal{N} + d(\imath_k \Sigma_6) -\frac{1}{2} d(\imath_k\Lambda_3)\wedge \imath_k C_4\,, \\
& C_4\rightarrow C_4+d\Lambda_3\,, \\
& d\omega^{(2)}\rightarrow d\omega^{(2)}-d(\imath_k\Lambda_3)\,,
\end{align}
the action is invariant up to a total derivative. In particular, the combination $\mathcal{K}_3$ is itself gauge-invariant. This will play a central role in what follows.

To make the action more explicit, we need to specify $d(\imath_k\mathcal{N})$, which in \cite{Eyras:1998hn} is defined implicitly through T-duality. The relevant relation in the T-dual Type IIA background is

\begin{equation}
\label{SUGRAeom}
d(e^{-2\tilde{\Phi}}\tilde{\star}d\tilde{B}_2)=-\frac{1}{2} \tilde{F}_4\wedge \tilde{F}_4\,,
\end{equation}
where tildes denote quantities in the T-dual Type IIA background. Following \cite{Calvo:2025usj}, this motivates the identification

\begin{equation}
d(\imath_k\mathcal{N})=e^{-2\tilde{\Phi}}\tilde{\star}d\tilde{B}_2+\frac{1}{2} \imath_k C_4\wedge \imath_k F_5\,.
\end{equation}
Denoting $e^{-2\tilde{\Phi}}\tilde{\star}d\tilde{B}_2=H_7$, we can therefore write the action as

\begin{equation}
S= \alpha_6 \int_{M_7} \left[ H_7+\frac{1}{2} \imath_k C_4\wedge \imath_k F_5+\frac{1}{2}d\omega^{(2)}\wedge d\mathcal{K}_3 \right]\,.
\end{equation}
Using $d\mathcal{K}_3=\imath_kF_5$, the last two terms can be combined, and the action takes the compact form

\begin{equation}
\label{SKK0}
S= \alpha_6 \int_{M_7} \left[H_7+\frac{1}{2} \mathcal{K}_3\wedge d\mathcal{K}_3 \right] \,,\qquad \mathcal{K}_3=d\omega^{(2)}+\imath_k C_4 \,.
\end{equation}

The important point is that the gauge-invariant worldvolume field strength $\mathcal{K}_3$ 
may not 
be globally well-defined in the presence of background flux. To see this explicitly, let us consider the configuration of \cite{Calvo:2025usj} in Klebanov-Witten (KW) theory. The non-BPS KK monopole wraps the seven-dimensional manifold $M_7=M_3\times B_4$, where $M_3\subset \partial AdS_5$ and $B_4=S^2\times S^2$ is the base of the $U(1)$ fibration $T^{1,1}$. The KK isometry is precisely this $U(1)$ direction, which we denote by $S^1_R$. The background carries $F_5$ flux, normalized so that

\begin{equation}
-\frac{1}{(2\pi)^3}\int_{B_4} \imath_kF_5=N\,.
\end{equation}

\begin{figure}
    \centering
    \includegraphics[width=0.25\linewidth]{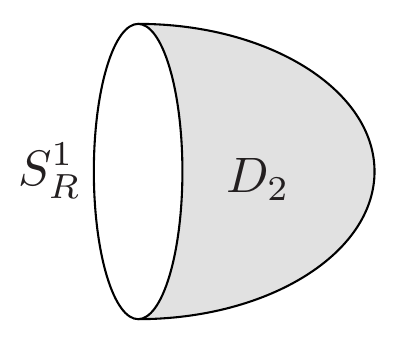}
    \caption{D4-brane embedding}
    \label{D2}
\end{figure}

Now, away from possible worldvolume sources, the definition of $\mathcal{K}_3$ implies $d\mathcal{K}_3=\imath_kF_5$. Integrating this relation over the compact four-cycle $B_4$ gives

\begin{equation}
\int_{B_4} d\mathcal{K}_3=-(2\pi)^3\,N\,.
\end{equation}
This is impossible if $\mathcal{K}_3$ is a smooth, globally defined three-form on $B_4$, since the integral of an exact four-form over a closed cycle must vanish. Thus the KK monopole, taken on its own, suffers from a Freed-Witten type of anomaly. The resolution is to allow a codimension-four source on its worldvolume, supplied by 
additional branes ending on the KK monopole. In the present case we need $N$ 
non-BPS D4-branes that wrap
$M_3 \times D_2$, where $D_2$ is a 2d disk such that $\partial D_2 = S^1_R$ (Fig. \ref{D2}).
The boundary of the non-BPS D4-branes maps to a copy of $M_3$ in the KK monopole.\footnote{This maps to a more familiar type of configuration in the T-dual Type IIA background. The T-dual of $T^{1,1}$ with $\int_{T^{1,1}} F_5 = (2\pi)^4 N$ along the $S^1$ fiber is topologically the product space $S^2 \times S^2 \times S^1$ with $\int_{S^2\times S^1} H_3 = (2\pi)^2$,
and $\int_{S^2\times S^2} F_4 = (2\pi)^3 N$. The non-BPS KK monopole becomes a non-BPS NS6-brane on $S^2\times S^2 \times M_3$, and the $N$ non-BPS D4-branes on $M_3\times D_2$ become $N$ non-BPS D3-branes
on $M_3 \times D_1$, that are suspended in $D_1$ (an interval) between the NS6-brane, and $N$ non-BPS D5-branes on $M_3\times S^2 \times S^1$. The endpoint of the D3-branes in the NS6-brane cancels the Freed-Witten anomaly on the NS6-brane due to the $F_4$ flux, and the endpoint of each D3-brane in each D5-brane cancels the Freed-Witten anomaly on each D5-brane due to the $H_3$ flux.}
The action of the non-BPS D4-branes, in the tachyon vacuum, is given by 
\begin{equation}
\label{D4action}
S_{D4} = - N\alpha_4
\int_{M_3\times D_2} F_5 \,.
\end{equation}
The cancellation of the Freed-Witten anomaly imposes a relation between the non-BPS D4-brane parameter $\alpha_4$ and 
the non-BPS KK monopole parameter $\alpha_6$,
\begin{equation}
\label{AlphaRelation}
\frac{\alpha_4}{\alpha_6} = \frac{T_{D4}}{T_{\widehat{KK}}}
=(2\pi)^2\alpha'  \,.
\end{equation}
The D4-brane action will in general depend on the choice of the disk $D_2$. 
The difference between the actions for different choices
$D_2$ and $D_2'$ is given by
\begin{equation}
S_{D4}(D_2)-S_{D4}(D_2') =
\mbox{} -\alpha_4 N \int_{M_3\times D_2} F_5 + \alpha_4 N \int_{M_3\times D_2'} F_5
= \mbox{} -\alpha_4 N \int_{M_3 \times S^2} F_5 \,,
\end{equation}
where the $S^2$ is obtained by gluing the two disks along their common $S^1_R$ boundary, with opposite relative orientation.
We will interpret this dependence in the next section.

The D4-brane ending on the KK monopole provides the magnetic source that cancels the Freed-Witten anomaly.
The modified Bianchi identity
\begin{equation}
\label{newK3}
d\mathcal{K}_3=\imath_kF_5+(2\pi)^3N\,\delta_4\,,\qquad \int_{B_4}\delta_4=1\,,
\end{equation}
gives
\begin{equation}
\int_{B_4} d\mathcal{K}_3= 0 \,.
\end{equation}
The action of the full non-BPS configuration includes the KK monopole action \eqref{SKK0}, 
as well as the D4-brane action \eqref{D4action}, with $\alpha_4$ given by \eqref{AlphaRelation}.
Due to the modification of $d\mathcal{K}_3$, it will be useful to re-express the CS-like term in the KK monopole action
in terms
of an eight-dimensional extension to $W_4\times B_4$, where $\partial W_4 = M_3$,
\begin{equation}
S=\alpha \,\left[\int_{M_3\times B_4} H_7+\int_{W_4\times B_4} \frac{1}{2}d\mathcal{K}_3\wedge d\mathcal{K}_3-(2\pi)^2N\, \int_{M_3\times D_2}F_5\right]\,,
\end{equation}
where from now on we use $\alpha \equiv \alpha_6$.

The full action depends in general on the choice of $W_4$, as well as on $D_2$, as we have already mentioned.
If $\mathcal{K}_3$ were a globally well-defined 3-form the action would be independent of
the choice of $W_4$, since
\begin{equation}
S(W_4)-S(W_4')=\frac{\alpha}{2}\int_{M_4\times B_4}d\mathcal{K}_3\wedge d\mathcal{K}_3 = \frac{\alpha}{2}\int_{M_4 \times B_4} d\left(\mathcal{K}_3\wedge d\mathcal{K}_3\right)=0\,,
\end{equation}
where $M_4$ 
is a closed space obtained by gluing $W_4$ and the orientation reversal of $W_4'$ along their common boundary $M_3$.
The inclusion of the open D4-branes indeed cancels the obstruction due to the RR flux through $B_4$,
but this only concerns the components of $d\mathcal{K}_3$ with four internal legs. In general there can be further obstructions, involving
$AdS_5$ components, so the argument above does not establish independence under arbitrary changes of $W_4$.

Whether such a dependence survives, and what it means, depends on the background. We return to this question for KW in section \ref{sec:fillinganomaly}.

\section{Evaluation in Klebanov-Witten}\label{sec:KW}

We now evaluate the complete KK--D4 operator in the Klebanov-Witten background. We follow the conventions of \cite{Calvo:2025usj} and \cite{Cassani:2010na}.  For convenience, we include a review of this material in appendix \ref{reduction}.

Using the Bianchi identity (\ref{newK3}) and eq. \eqref{imathF5} in the Appendix,
we obtain

\begin{equation}
S=\alpha\,\left[\int_{M_3 \times B_4} H_7+\int_{W_4\times B_4} \frac{1}{2}\imath_k F_5\wedge \imath_kF_5 - \frac{2}{3} (2\pi)^3 N\,\int_{W_4}f_4-(2\pi)^2N\int_{M_3\times D_2}F_5\right]\,.
\end{equation}
It is useful to split the action into three parts:
\begin{eqnarray}
S_{\rm KK}&=&\alpha \,\left[\int_{M_3\times B_4} H_7+\int_{W_4 \times B_4} \frac{1}{2}\imath_k F_5\wedge \imath_kF_5\right]\\
\label{SourceTerm}
S_{\rm source}&=&\mbox{} - \alpha \,(2\pi)^2\,N \,\frac{4\pi}{3}\,\int_{W_4}f_4\\
S_{\rm D4} &=& \mbox{} -\alpha \,(2\pi)^2\,N \, \int_{M_3\times D_2}F_5
\end{eqnarray}
corresponding respectively to the action of the bare KK monopole, the worldvolume source term, 
and the D4-brane action.

Let us start with the D4-brane action $S_{\rm D4}$. 
Using the explicit expression for $F_5$ (see appendix \ref{reduction}), the relevant part of $F_5$ is
\begin{equation}
F_5\supset  \left( \left(\frac{2}{k}\right)^{\frac{2}{3}}\frac{2k}{3} \star dA_B +\frac{4k}{9} A_R\wedge dA_B\right)\wedge \Phi +\left( \left(\frac{2}{k}\right)^{\frac{2}{3}} \frac{k}{3} \star dA_R-\frac{2k}{9}A_R\wedge dA_R\right)\wedge J  \,,
\end{equation}
where $k=27\pi N/2$, and $A_B$ and $A_R$ are the gauge fields dual to the baryon number symmetry and the R-symmetry, respectively. The 2-forms $J$ and $\Phi$ are defined in Appendix \ref{app:conifoldgeometry}. 
It will also be useful to express things in terms of the anomaly coefficients $\kappa_R=\frac{3}{2}N^2$ and $\kappa_B=-2N^2$.
Using
\begin{equation}
\int_{D_2} J = \frac{1}{2} \int_{S^1_R} \eta = \frac{2\pi}{3}\,,
\end{equation}
and defining
\begin{equation}
\label{phi}
\phi = \int_{D_2} \Phi \,,
\end{equation}
we get
\begin{equation}
S_{D4} = \mbox{} - \alpha \left[\phi \mathcal{B}+\frac{2}{3}(2\pi)^5\int_{M_3}\left(g_R^{-2}\star dA_R-\frac{\kappa_R}{4\pi}A_R\wedge dA_R\right)\right]\,,
\label{D4}
\end{equation}
where we have defined 
\begin{equation}
\mathcal{B}=(2\pi)^4\frac{3}{2}\int_{M_3}\left(g_B^{-2}\star dA_B-\frac{\kappa_B}{2\pi}A_R\wedge dA_B\right)\,.
\label{baryonicD}
\end{equation}
The latter corresponds to a baryon symmetry operator. 
For the source term $S_{\rm source}$, we use the on-shell primitive $a_3=a_3^I$, shown in eq. \eqref{a3}, which gives
\begin{equation}
S_{\rm source}= \mbox{} - \alpha (2\pi)^2N\frac{4\pi}{3}\int_{M_3}a_3^I=
\alpha \frac{2}{3}(2\pi)^5\int_{M_3}\left(g_R^{-2}\star dA_R-\frac{\kappa_R}{4\pi}A_R\wedge dA_R\right)\,.
\label{crossI}
\end{equation}
This precisely cancels the non-baryonic contribution in $S_{D4}$ \eqref{D4}.
The full action is then simply the bare KK monopole term plus baryonic symmetry dressing:
\begin{equation}
S= S_{\rm KK} - \alpha \phi \mathcal{B} \,.
\label{totalI}
\end{equation}

The remaining computation of $S_{\rm KK}$
was carried out in \cite{Calvo:2025usj}. 
The general expression is given by

\begin{equation}
S_{\rm KK}= \alpha \int_{M_3}\left[ \mbox{} -\frac{16\pi^2}{81}\left(\frac{k}{2}\right)^{\frac{4}{3}}\star dA-\frac{16\pi^2}{81}a_1^{\Phi}\wedge da_1^{\Phi}+\frac{16\pi^2}{81}a_1^J\wedge da_1^J+\frac{32\pi^2k}{81}a_3 \right] \,,
\label{sourcefreeIpre}
\end{equation}
where $a_3$ satisfies $da_3 = f_4$.
Substituting $a_3=a_3^I$, as above, we obtain (eq. (4.19) in \cite{Calvo:2025usj})

\begin{equation}
S_{\rm KK}=\mbox{} -(2\pi)^5 \alpha \int_{M_3}\left(g_R^{-2}\star dA_R-\frac{\kappa_B}{4\pi}A_B\wedge dA_B-\frac{\kappa_R}{4\pi}A_R\wedge dA_R\right) \equiv \alpha \mathcal{R}\,,
\label{sourcefreeI}
\end{equation}
which corresponds to an R-symmetry operator.
The full KK-D4 configuration then has

\begin{equation}
\label{FullAction}
S=\alpha\,\mathcal{R}-\alpha \phi \mathcal{B}\,,
\end{equation}
reproducing the $U(1)_R$ symmetry operator of \cite{Calvo:2025usj}, up to baryonic symmetry dressing. 
This reflects the ambiguity to mix $U(1)_R$ and $U(1)_B$. In the holographic dual one can add
an additional non-BPS D4-brane wrapping the $S^2$ cycle  contributing $\alpha_4'\mathcal{B}$. Taking
$\alpha'_4 = \alpha \phi$ cancels the dressing in (\ref{FullAction}).

In conclusion, the inclusion of the open D4-branes, as required by the Freed-Witten anomaly, does not change the result
of \cite{Calvo:2025usj}, namely that the $U(1)_R$ symmetry operator, modulo a $U(1)_B$ symmetry operator, 
in Klebanov-Witten theory is dual to the non-BPS KK monopole.\footnote{We have omitted the worldvolume scalar modes arising from the reduction of $\omega^{(2)}$, discussed in eq. (4.18) of \cite{Calvo:2025usj}. These modes restore the gauge-invariant combinations $A_R+d\rho_R$ and $A_B+d\rho_B$ in the symmetry operator. Since the corresponding $d\omega^{(2)}$ has two internal legs, $d\omega^{(2)}\wedge\delta_4=0$, and the D4-brane completion does not modify their role. Note that $d\omega^{(2)}$ drops out of $d\mathcal K_3$ away from the sources, so these modes are not visible in the bulk integral of $d\mathcal K_3\wedge d\mathcal K_3$: they enter through the boundary form $\mathcal K_3\wedge d\mathcal K_3$. Thus, their contribution can be restored exactly as in \cite{Calvo:2025usj}, without affecting the cancellation discussed above.
}

However, there are three potential ambiguities that should be addressed.
The first is related to the choice of 3-form $a_3$ such that $da_3 = f_4$, and the other two are
related to the choice of the open manifolds $D_2$ and $W_4$.

\subsection{Dependence on $a_3$}\label{sec:alternativea3}

Let us repeat the steps leading to eqs. \eqref{D4}, \eqref{crossI} and \eqref{sourcefreeI}, but using the alternative on-shell primitive $a_3^{II}$. As reviewed in appendix \ref{reduction}, the two expressions differ by a closed three-form

\begin{equation}
a_3^{II}-a_3^I=\frac{81\pi^3}{k}\,J_R\,,\qquad  J_R=g_R^{-2}\star dA_R-\frac{\kappa_B}{4\pi}A_B\wedge dA_B-\frac{\kappa_R}{4\pi}A_R\wedge dA_R\,,\qquad dJ_R=0\,.
\label{JRdiff}
\end{equation}
With $\mathcal{R}$ introduced in eq. \eqref{sourcefreeI}, we have $\mathcal{R}=-(2\pi)^5\int_{M_3}J_R$. The D4-brane action $S_{D4}$ depends only on $F_5$, and hence is the same as in eq. \eqref{D4}. 
However the source term $S_{\rm source}$ changes, and is now given by
\begin{equation}
S_{\rm source}= \mbox{} - \alpha (2\pi)^2N\frac{4\pi}{3}\int_{M_3}a_3^{II}= \alpha \mathcal{R} + 
\alpha \frac{2}{3}(2\pi)^5\int_{M_3}\left(g_R^{-2}\star dA_R-\frac{\kappa_R}{4\pi}A_R\wedge dA_R\right)\,.
\end{equation}
Combined with the D4-brane action this gives
\begin{equation}
S_{\rm source} + S_{\rm D4}= \alpha \mathcal{R} -\alpha \phi\mathcal{B}\,,
\label{FWII}
\end{equation}
which is the same as the action of the full configuration that we previously obtained with $a_3 = a_3^I$.
Indeed, using instead $a_3 = a_3^{II}$ in \eqref{sourcefreeIpre} results in a vanishing contribution of the KK monopole,
\begin{equation}
\left. S_{\rm KK}\right|_{a_3=a_3^{II}}=0\,.
\label{sourcefreeII}
\end{equation}
The total action is again
\begin{equation}
S=\alpha\mathcal{R}-\alpha\phi \mathcal{B} \,.
\label{totalII}
\end{equation}

In fact, the independence of the choice of $a_3$ can be seen a priori.
The $a_3$ dependence in the KK monopole contribution \eqref{sourcefreeIpre} can be re-expressed as
\begin{equation}
\alpha \frac{32 \pi^2 k}{81} \int_{M_3} a_3 = \alpha \frac{32\pi^2k}{81}\int_{W_4}f_4= \alpha \frac{16\pi^3N}{3}\int_{W_4}f_4\,,
\end{equation}
which exactly cancels the source term \eqref{SourceTerm}.
The total action is once again \eqref{totalII}.

Hence, the cancellation itself requires neither a choice of primitive for $f_4$ nor the five-dimensional equations of motion; the remaining terms reproduce precisely $\mathcal{R}-\phi\mathcal{B}$ in the KW reduction, and the two calculations above simply provide different on-shell representations of this same result. We stress that the separate contributions depend on the choice of $a_3$ when expressed as boundary terms. Such expressions require a compatible global extension, and the two primitives need not both extend over the same $W_4$. However, their sum is independent of this choice, as the cancellation above makes manifest.

\subsection{Dependence on $D_2$}

Let us now discuss the dependence on the choice of the disk $D_2$. 
The only quantity that depends on this choice is $\phi$, defined in \eqref{phi}. The difference between two 
choices is given by 
\begin{equation}
\Delta \phi = \phi(D_2)-\phi(D_2')=\int_{D_2}\Phi-\int_{D_2'}\Phi=\int_{M_2}\Phi
\end{equation}
where $M_2$ is a closed manifold formed by gluing $D_2$ and $D_2'$ along their common boundary.
Recalling that $\Phi$ is proportional to the volume 2-form of the 2-cycle in $T^{1,1}$, and using the conventions reviewed in Appendix B, this gives
\begin{equation}
\Delta \phi =\frac{4\pi}{3}\, n\,.
\end{equation}
This only changes the baryonic symmetry component. The R-symmetry component remains the same.

\subsection{Dependence on $W_4$}\label{sec:fillinganomaly}

We now return to the possible dependence on the choice of $W_4$.
Using the KW reduction reviewed in appendix \ref{reduction}, and writing $F_J=da_1^J$ and $F_\Phi=da_1^\Phi$, the sourced Bianchi identity in eq. \eqref{newK3} reads

\begin{equation}
\label{K3components}
 d\mathcal{K}_3=\underbrace{-\frac{2k}{3}J\wedge J+(2\pi)^3N\delta_4}_{(0,4)}-\underbrace{\frac{2}{3}\left(F_J\wedge J+F_\Phi\wedge\Phi\right)}_{(2,2)}-\underbrace{\frac{2}{3}f_4}_{(4,0)}\,,
\end{equation}
where $(p,q)$ denotes the number of legs along $(W_4,B_4)$. The first term is cohomologically trivial due to the D4-brane sources, but the other two terms may not be. For example there may be a nontrivial flux of $F_J$ (or $F_\Phi$) corresponding to
a nontrivial class in $H^2(W_4)$.
Thus $\mathcal{K}_3$ is not necessarily a global three-form on $W_4\times B_4$.
The difference between two choices $W_4$ and $W_4'$ is given by
\begin{equation}
S(W_4)-S(W_4')=\frac{\alpha}{2}\int_{M_4\times B_4}d\mathcal{K}_3\wedge d\mathcal{K}_3 \,.
\end{equation}
Using the formulae in appendix \ref{app:conifoldgeometry} to evaluate the integrals, we obtain
\begin{equation}
\label{fillingdependence}
S(W_4)-S(W_4')=\frac{16\pi^2\alpha}{81}\int_{M_4}\left(F_J\wedge F_J-F_\Phi\wedge F_\Phi\right)\,.
\end{equation}
Setting the massive vector to zero, the KW reduction gives $a_1^J=-\frac{k}{3}A_R$ and $a_1^\Phi=\frac{2k}{3}A_B$. Therefore the difference becomes

\begin{equation}
\label{fillinganomaly}
S(W_4)-S(W_4')=(2\pi)^5\alpha\int_{M_4}\left(\frac{\kappa_R}{12\pi}F_R\wedge F_R+\frac{\kappa_B}{4\pi}F_B\wedge F_B\right)\,,
\end{equation}
where $F_R=dA_R$ and $F_B=dA_B$, with the anomaly coefficients defined above. This is precisely the four-form entering the variation of the five-dimensional Chern-Simons action of \cite{Calvo:2025usj} under an $R$-symmetry gauge transformation. In the normalization where that action has an overall factor $1/(2\pi)$, its variation is $\delta_\beta S_{\rm CS}=\frac{1}{2\pi}\int\beta\left(\frac{\kappa_R}{12\pi}F_R^2+\frac{\kappa_B}{4\pi}F_B^2\right)$. Matching the two expressions identifies the physical angular parameter as $\beta=\pm(2\pi)^6\alpha$, with the sign depending on orientations. Thus the remaining dependence on $W_4$ reproduces the $U(1)_R$ and mixed $U(1)_RU(1)_B$
anomalies, rather than a further obstruction associated with the internal flux.

The interpretation depends on the boundary conditions, as in \cite{Calvo:2025usj}. The cubic $R$-symmetry anomaly requires Dirichlet boundary conditions for $A_R$; in the flat boundary backgrounds considered there we furthermore set $F_R=0$. This removes the $F_R\wedge F_R$ contribution for extensions chosen to preserve this flatness. It is worth pointing out that Dirichlet boundary conditions alone do not require $F_R$ to vanish on an arbitrary extension. They only require it to be a fixed background, generically simply contributing a fixed phase to the operator. If $A_B$ is also a fixed flat background, as in the ungauged KW theory, the remaining contribution vanishes for such extensions. When the baryonic symmetry is gauged, $A_B$ is dynamical and may carry nontrivial flux, leaving the mixed $RBB$ anomaly proportional to $F_B\wedge F_B$. In that case the dependence on the extension is not merely a phase fixed by a background, and additional three-dimensional topological degrees of freedom may be needed to obtain the non-invertible operators discussed in \cite{Calvo:2025usj} for appropriate symmetry parameters. The D4-branes remove the internal Freed-Witten obstruction, 
while the remaining dependence on $W_4$ reflects the anomaly of the four-dimensional theory.

Unlike the $R$-symmetry operator, the baryonic D4-brane operator does not have an analogous anomalous extension dependence in the conventions of \cite{Calvo:2025usj}. Indeed, the mixed Chern-Simons coupling is written as $A_R\wedge F_B\wedge F_B$, which is invariant under baryonic gauge transformations $A_B\to A_B+d\beta_B$. In a different representative, related by a boundary counterterm, the mixed anomaly can instead appear proportional to $F_R\wedge F_B$; it vanishes for the flat $R$-symmetry backgrounds considered above. Thus the absence of a baryonic anomaly is a property of the gauge-invariant choice of representative, rather than a consequence of Dirichlet conditions alone.

\section*{Acknowledgements}

O.B. is partially supported by the Israel Science Foundation under grant no. 1254/22, and by the US-Israel Binational Science Foundation under grant no. 2022100. D.R-G. is partially supported by the Spanish national grant NAC-ES-PUB-ASV-2025 PID2024-161500NB-I00. We would like to thank F. Mignosa and T. Waddleton for collaborations on related topics. We acknowledge the assistance of ChatGPT (OpenAI) and Claude (Anthropic) with scientific discussions, calculations, and manuscript preparation. The authors take full responsibility for the content of this work.

\appendix

\section{The Klebanov--Witten reduction}\label{reduction}

We use the Cassani--Faedo consistent truncation of Type IIB supergravity on $T^{1,1}$ \cite{Cassani:2010na}, which retains the gravity and Betti multiplets. Here we summarize the vector sector in the conventions of \cite[sec. 3.1]{Calvo:2025usj}. Near the AdS boundary, the fields relevant to the continuous charge measurement are the gauge fields dual to the $R$-symmetry and baryonic currents. We keep their kinetic and topological terms, and retain the massive vector and its St\"uckelberg scalar initially to make the reduction dictionary explicit.

In the KW vacuum, the metric scalars and flux parameter obey

\begin{equation}
w=0,\qquad u=v=\frac14\log\frac{k}{2},\qquad k=2L^4,\qquad L^4=\frac{27\pi N}{4}.
\end{equation}
Here $L$ is the ten-dimensional AdS radius in the conventions of \cite{Calvo:2025usj}. The constant $k$ is fixed by flux quantization and is distinct from the Killing vector in $\imath_k$. The vacuum metric is

\begin{equation}
ds_{10}^2=\left(\frac{2}{k}\right)^{5/6}ds_{\mathrm{AdS}_5}^2+ \left(\frac{k}{2}\right)^{1/2}ds_{T^{1,1}}^2,
\end{equation}
where $ds_{\mathrm{AdS}_5}^2$ is in the five-dimensional Einstein-frame convention, and the internal metric and forms are given in appendix \ref{app:conifoldgeometry}.

The metric vector $A$ gauges the fibre through $\eta+A$. It also enters the five-form, while $a_1^J$ and $a_1^\Phi$ enter through the five-form alone. The part of the five-form expansion relevant to the vector sector is

\begin{align}
F_5={}&(f_3^\Phi+f_2^\Phi\wedge A)\wedge\Phi +(f_3^J+f_2^J\wedge A)\wedge J + f_2^\Phi\wedge\Phi\wedge\eta+f_2^J\wedge J\wedge\eta\nonumber\\
&+k J\wedge J\wedge(\eta+A)+f_1\wedge J\wedge J+f_4\wedge(\eta+A),
\end{align}
with $\star$ the five-dimensional Hodge star and

\begin{align}
f_2^J&=da_1^J, & f_3^J&=-\left(\frac2k\right)^{2/3}\star da_1^J,\\
f_2^\Phi&=da_1^\Phi, & f_3^\Phi&=\left(\frac2k\right)^{2/3}\star da_1^\Phi,\\
f_1&=da-2a_1^J-kA, & f_4&=\frac{8}{k^2}\star f_1.
\end{align}
The five-dimensional vector action is

\begin{align}
S_{\mathrm{vec}}=\frac{1}{2\kappa_5^2}\int_{M_5}\bigg[ &-\left(\frac2k\right)^{2/3}\bigl(|da_1^J|^2+|da_1^\Phi|^2\bigr) -\frac12\left(\frac{k}{2}\right)^{4/3}|dA|^2 -2\left(\frac2k\right)^2|f_1|^2\nonumber\\
&+A\wedge da_1^J\wedge da_1^J -A\wedge da_1^\Phi\wedge da_1^\Phi\bigg],
\end{align}
where $|X|^2$ denotes $X\wedge\star X$ in the integrand. The overall normalization is

\[
1/(2\kappa_5^2)=\mathrm{Vol}(T^{1,1})/(2\kappa_{10}^2)=27N^2/(32\pi^2k^2).
\]
The vector equations are

\begin{align}
\label{app:kw-eom-j}
d\star da_1^J-2\left(\frac{k}{2}\right)^{2/3}f_4 -\left(\frac{k}{2}\right)^{2/3}dA\wedge da_1^J&=0,\\
\label{app:kw-eom-a}
d\star dA+\left(\frac2k\right)^{4/3} \bigl(da_1^\Phi\wedge da_1^\Phi-da_1^J\wedge da_1^J-2kf_4\bigr)&=0,\\
d\star da_1^\Phi+\left(\frac{k}{2}\right)^{2/3}dA\wedge da_1^\Phi&=0.
\end{align}

The scalar $a$ gives a St\"uckelberg mass to the combination $2a_1^J+kA$. The orthogonal massless combination gives the $R$-symmetry vector, while $a_1^\Phi$ gives the baryonic vector. In terms of the fibre angle $\varphi=\psi/2$, the shift $\varphi\rightarrow\varphi+\lambda$ is compensated by

\begin{equation}
A\rightarrow A+\frac23 d\lambda,\qquad \oint d\lambda\in 2\pi\mathbb Z.
\end{equation}
We normalize the massless field by $A_R\rightarrow A_R+d\lambda$. Since $A_M$ is invariant under this transformation, the factor $2/3$ in the shift of $A$ fixes the coefficient of $A_R$ in the decomposition of $A$. With this normalization, the basis that diagonalizes the kinetic terms is

\begin{equation}
\label{app:kwvectordictionary}
a_1^\Phi=\frac{2k}{3}A_B,\qquad A=\frac23 A_R+A_M,\qquad a_1^J=-\frac{k}{3}A_R+\frac{k}{4}A_M,
\end{equation}
where $A_M$ is the massive vector.

\subsection{The massless symmetry theory}

Restricting the action to the massless vectors gives the symmetry theory in \cite[eqs. (3.18)--(3.20)]{Calvo:2025usj}. With $F_X=dA_X$ for $X=R,B$, it is

\begin{align}
S_{\mathrm{SymTh}}&=\frac{1}{2\pi}\int_{AdS_5}\bigg[ -\frac{1}{2g_R^2}F_R\wedge\star F_R -\frac{1}{2g_B^2}F_B\wedge\star F_B\nonumber\\
&\qquad +\frac{\kappa_R}{12\pi}A_R\wedge F_R\wedge F_R +\frac{\kappa_B}{4\pi}A_R\wedge F_B\wedge F_B\bigg],
\end{align}
where

\begin{align}
g_R^{-2}&=\frac{9N^2}{16\pi}\left(\frac2k\right)^{2/3},\qquad g_B^{-2}=\frac{3N^2}{2\pi}\left(\frac2k\right)^{2/3},\\
\kappa_R&=\mathcal A_{RRR}=\frac32N^2,\qquad \kappa_B=\mathcal A_{RBB}=-2N^2.
\end{align}
The Chern--Simons coefficients reproduce the KW anomalies at leading order in large $N$ \cite{Benvenuti:2006xg}. The normalization here assigns $R$-charge $1/2$ to the bifundamentals. For the charged and topological operators, the holonomy conventions and their linking phases, we refer to \cite[sec. 3.2]{Calvo:2025usj}.

\subsection{Field strengths and three-form primitives for the KK coupling}

We now specialize the reduction to the combinations entering the completed KK--D4 action. The dictionary \eqref{app:kwvectordictionary} at $A_M=0$ gives

\begin{equation}
A=\frac{2}{3} A_R\,,\qquad a_1^J=-\frac{k}{3}A_R\,,\qquad a_1^\Phi=\frac{2k}{3}A_B\,.
\end{equation}

From eq. (4.15) of \cite{Calvo:2025usj}, we have

\begin{equation}
H_7=\frac{2}{9} \left(\frac{k}{2}\right)^{\frac{4}{3}}\,\star dA\wedge \Phi\wedge \Phi\,.
\end{equation}
In turn, eq. (4.16) of \cite{Calvo:2025usj} gives

\begin{equation}
\label{imathF5}
\imath_kF_5=-\frac{2}{3}da_1^{\Phi}\wedge \Phi-\frac{2}{3}da_1^J\wedge J-\frac{2k}{3}J\wedge J-\frac{2}{3}f_4\,.
\end{equation}

As discussed in section \ref{nonBPSKKandFW}, the Chern-Simons-like term is defined through an extension to $W_8$. In particular, the relevant terms in the eight-form obtained from eq. \eqref{imathF5} are

\begin{equation}
\imath_kF_5\wedge \imath_k F_5=\frac{4}{9}da_1^{\Phi}\wedge da_1^{\Phi} \wedge \Phi\wedge \Phi+\frac{4}{9}da_1^J\wedge da_1^J\wedge J\wedge J +\frac{8k}{9}f_4\wedge J\wedge J\,.
\end{equation}
Thus, when writing the corresponding contribution in terms of potentials, we obtain

\begin{equation}
\imath_kC_4\wedge \imath_k F_5=\frac{4}{9}a_1^{\Phi}\wedge da_1^{\Phi} \wedge \Phi\wedge \Phi+\frac{4}{9}a_1^J\wedge da_1^J\wedge J\wedge J +\frac{8k}{9}a_3\wedge J\wedge J\,,
\end{equation}
where $da_3=f_4$. Equations \eqref{app:kw-eom-j} and \eqref{app:kw-eom-a} give two natural choices of primitive for $f_4$, with $da_3^I=da_3^{II}=f_4$ on shell. In terms of the massless gauge fields $A_R$ and $A_B$, they read

\begin{align}
\label{a3}
& a^I_3=-\frac{1}{3}\left(\frac{k}{2}\right)^{\frac{1}{3}} \,\star dA_R+\frac{k}{9}A_R\wedge dA_R\,,\\
&  a^{II}_3=\frac{1}{3k} \left(\frac{k}{2}\right)^{\frac{4}{3}}\,\star dA_R+ \frac{2k}{9} A_B\wedge dA_B-\frac{k}{18} A_R\wedge dA_R\,.
\end{align}
Their difference takes the particularly suggestive form

\begin{equation}
\label{adifference}
a_3^{II}-a_3^I=\frac{81\pi^3}{k}\left(g_R^{-2} \star dA_R- \frac{\kappa_B}{4\pi}A_B\wedge dA_B -\frac{\kappa_R}{4\pi}A_R\wedge dA_R\right)\,.
\end{equation}

The three-form in parentheses is the conserved current entering the R-symmetry charge. Its exterior derivative vanishes by the equations of motion, so $d(a_3^{II}-a_3^I)=0$ on shell, consistently with the fact that both expressions reproduce the same $f_4$. As emphasized in section \ref{sec:alternativea3}, this need not imply that the two choices are related by a globally well-defined gauge transformation.

\section{Geometry and periods of $T^{1,1}$}\label{app:conifoldgeometry}

We collect the internal conventions of \cite[app. A]{Calvo:2025usj}, following \cite{Cassani:2010na}. Let

\begin{equation}
\omega_i=\sin\theta_i\,d\theta_i\wedge d\phi_i,\qquad \eta=-\frac13\bigl(d\psi+\cos\theta_1\,d\phi_1+\cos\theta_2\,d\phi_2\bigr).
\end{equation}
Here $0\leq\theta_i\leq\pi$, $\phi_i$ has period $2\pi$ and $\psi$ has period $4\pi$. The metric and invariant two-forms are

\begin{align}
ds_{T^{1,1}}^2&=\eta^2+\frac16\sum_{i=1}^2 \bigl(d\theta_i^2+\sin^2\theta_i\,d\phi_i^2\bigr),\\
J&=\frac16(\omega_1+\omega_2)=\frac12 d\eta,\qquad \Phi=\frac16(\omega_1-\omega_2).
\end{align}
The closed forms $\Phi$ and $\Phi\wedge\eta$ span $H^2(T^{1,1};\mathbb R)$ and $H^3(T^{1,1};\mathbb R)$, respectively. A representative $\Sigma_2$ is the section at fixed $\psi$ over the anti-diagonal $\theta_2=\pi-\theta_1$, $\phi_2=\phi_1$. A representative $\Sigma_3$ is the full Hopf lift of the first factor sphere, obtained by fixing $(\theta_2,\phi_2)$. With the cycle orientations chosen for positive periods and the base given the product orientation, $ J|_{\Sigma_2}=0$ and 

\begin{equation}
\int_{\Sigma_2}\Phi=\frac{4\pi}{3},\qquad \int_{\Sigma_3}\Phi\wedge\eta=\int_{\Sigma_3}J\wedge\eta=\frac{8\pi^2}{9}\,,\qquad \int_{B_4} J\wedge J=8\pi^2/9\,, \qquad \int_{B_4}\Phi\wedge\Phi=-\frac{8\pi^2}{9}.
\end{equation}

\end{document}